\documentclass[reprint, preprintnumbers, aps, prd, floatfix, superscriptaddress, nofootinbib]{revtex4-2}

\usepackage{silence}
\usepackage{amssymb, amsmath, physics, graphicx, xcolor, orcidlink, fontawesome, hyperref, bm, mathrsfs}

\newcommand{\DAMTP}{Department of Applied Mathematics and Theoretical Physics, Centre for Mathematical Sciences, University of Cambridge, Wilberforce Road, Cambridge, CB3 0WA, United Kingdom}
\newcommand{\SJC}{St John's College, Cambridge, CB2 1TP, United Kingdom}

\begin{document}

\title{METRICS: An open-source framework for metric perturbations with spectral methods in the Regge-Wheeler and harmonic gauges}

\author{Adrian Ka-Wai Chung\,\orcidlink{0000-0003-2020-3254}}
\email{kwc43@cam.ac.uk}
\affiliation{\SJC} \affiliation{\DAMTP}

\date{\today}

\begin{abstract}
We present an extended version of \textit{Metric pErTuRbations wIth speCtral methodS} (METRICS), implemented in the Regge-Wheeler and harmonic gauges using hyperboloidal slicing.
METRICS computes the quasinormal-mode frequencies and associated metric perturbations of black holes by directly solving the linearized field equations without requiring their decoupling or separation into radial and angular equations.
In contrast to the original implementation, the perturbation operators are now assembled numerically from the background geometry, eliminating the need for explicit symbolic expressions for the linearized field equations.
We validate both gauge formulations by computing the fundamental and first-overtone quadrupolar quasinormal modes of Kerr black holes with dimensionless spins up to $a=0.95$.
The computed frequencies agree with those obtained by solving the Teukolsky equation, with maximum fractional errors of approximately $10^{-7}$ and $10^{-5}$ for the fundamental mode and first overtone, respectively.
The accuracy of the computed metric perturbations is further demonstrated by reconstructing the Teukolsky variable from the metric eigenfunctions.
The extended METRICS is implemented in \texttt{Python} and released as open-source code, providing a validated numerical framework that can be adapted to black-hole perturbation problems within and beyond general relativity.
\end{abstract}

\maketitle

\section{Introduction}

The ringdown of a binary black-hole merger provides a means of probing the properties of the remnant black hole through its quasinormal modes \cite{Berti:2025hly}.
Measurements of these quasinormal modes can be used to test the nature of gravity \cite{Dreyer:2003bv, LIGOScientific:2020tif,LIGOScientific:2021sio,LIGOScientific:2025wao,LIGOScientific:2026wpt,LIGOScientific:2026oim,Carullo:2021dui,Maenaut:2024oci,Chung:2025ucb,Chung:2026nwo,Volkel:2026qqz,DeSimone:2026jqv}, search for physics beyond the Standard Model \cite{Lui:2026osx,Chung:2026fbp}, and probe the environments of black holes \cite{Barausse:2014tra,Cardoso:2021wlq,Feng:2022evy,Figueiredo:2023gas,Speeney:2024mas,Spieksma:2024voy,Pezzella:2024tkf,Lui:2026aaz}.

Extracting physics from black-hole ringdown signals requires accurate computations of the quasinormal-mode spectra of rotating black holes in different physical scenarios.
This has motivated the development of perturbation formalisms and numerical methods for computing quasinormal modes in modified gravity theories \cite{Cardoso:2009pk,Blazquez-Salcedo:2016enn,Blazquez-Salcedo:2017txk,Wagle:2021tam,Pierini:2021jxd,Pierini:2022eim,Wagle:2023fwl,Chung:2024vaf,Chung_2024b,Cano:2024ezp,Blazquez-Salcedo:2024oek,Chung:2025gyg,Li:2025fci,Lui_Chung_2026} and in the presence of matter
\cite{Barausse:2014tra,Cardoso:2021wlq,Feng:2022evy,
Figueiredo:2023gas,Speeney:2024mas,Spieksma:2024voy,
Pezzella:2024tkf,Lui:2026aaz}.
While gravitational perturbations of Kerr black holes in General Relativity can be described by the Teukolsky equation \cite{Teukolsky1972,Teukolsky1973,Teukolsky1974}, extensions of this formalism have enabled the study of rotating black-hole perturbations in modified gravity theories 
\cite{Li:2022pcy,Hussain:2022ins,Li:2023ulk,Wagle:2023fwl,Cano:2023tmv}.

Complementary to curvature-based formulations, spectral methods provide a means of solving coupled perturbation equations without requiring their separation into radial and angular equations, and have been employed to solve the coupled field equations for metric and additional-field perturbations \cite{Dias:2014eua,Dias:2015wqa,Chung:2023wkd,Blazquez-Salcedo:2023hwg}.
One such framework is \textit{Metric pErTuRbations wIth speCtral methodS} 
(METRICS), which computes QNM frequencies and their associated metric perturbations without requiring the decoupling or separation of the linearized field equations.
Originally developed for black holes in General Relativity \cite{Chung:2023zdq,Chung:2023wkd}, METRICS has subsequently been extended to rotating black holes in modified gravity theories \cite{Chung:2024vaf,Chung_2024b,Chung:2025gyg,Lui:2026osx} and black-hole-and-matter systems \cite{Lui:2026aaz}.

In this paper, we present an extended and open-source version of METRICS, designed to facilitate its adaptation to different black-hole perturbation problems.
The code is implemented in \texttt{Python} and is publicly available at \cite{Chung:METRICS}.
The extended METRICS incorporates three major developments relative to its original implementation.
First, we adopt hyperboloidal slicing, with spatial hypersurfaces extending from the future event horizon to future null infinity \cite{Zenginoglu:2011jz,PanossoMacedo:2019npm, Ripley:2022ypi}.
This provides a geometrical framework for incorporating the QNM boundary conditions into the perturbation ansatz.
Second, in addition to the original Regge-Wheeler gauge formulation, we implement the harmonic gauge, in which the reduced linearized Einstein equations take the form of coupled tensor wave equations.
Third, the perturbation operators are assembled numerically from the background geometry and spectral basis functions, without requiring explicit symbolic expressions for the linearized field equations.
These developments facilitate the adaptation of METRICS to different background spacetimes and perturbation equations.

We validate both gauge formulations by computing the gravitational quasinormal-mode frequencies and their associated metric perturbations for Kerr black holes.
We assess their spectral convergence and compare their frequencies and reconstructed curvature perturbations with independent solutions of the Teukolsky equation.
The remainder of this paper is organized as follows.
In Sec.~\ref{sec:metrics_method}, we present the formulations of the metric perturbations in hyperboloidal coordinates.
In Sec.~\ref{sec:metrics_numerics}, we describe the spectral expansions and numerical implementation.
In Sec.~\ref{sec:numerical_results}, we present the numerical validation of the extended METRICS.
Finally, we discuss its applicability and conclude.

Throughout this paper, we adopt units in which $G=c=1$, the metric signature $(-,+,+,+)$, and the curvature convention $[\nabla_\rho,\nabla_\sigma]V^\mu=R^\mu{}_{\nu\rho\sigma}V^\nu$.
We denote the dimensionless black-hole spin by $a=J/M^2$ and define $\chi=\cos\theta$, where $\theta$ is the polar angle.

\section{Formulation of the problem}
\label{sec:metrics_method}

In this section, we formulate the perturbation problem on hyperboloidal slices and by constructing metric perturbations in the harmonic gauge. 
For comparison, we also construct solutions in the Regge-Wheeler gauge, with the gauge prescription in~\cite{Chung:2023wkd} transformed to the same slicing. 

\subsection{Kerr spacetime in hyperboloidal slicing}
\label{subsec:metrics_background}

We consider metric perturbations of the Kerr black hole in the ingoing Kerr coordinates $(v,r,\theta,\varphi)$,
\begin{equation}
\begin{split}
v&=t+r_* , \\
\varphi&=\phi+\psi(r),\\
    \label{eq:metrics_ingoing_coords}
\end{split}
\end{equation}
where $r_*$ and $\psi(r)$ are chosen to be \cite{Poisson:2009pwt}
\begin{equation}
\begin{split}
r_* &= r+2M\log\left(\frac{r-r_-}{M}\right)+\frac{2Mr_+}{r_+-r_-} \log \left(\frac{r-r_+}{r-r_-}\right),\\
\psi(r)&=\frac{M a}{r_+-r_-}\log \left(\frac{r-r_+}{r-r_-}\right). 
\end{split}
\end{equation}
Here $r_{\pm} = M\left( 1\pm\sqrt{1-a^2}\right)$ are the radial coordinates of the outer and inner horizons, respectively of the black hole, and $0\leq a<1$ is the dimensionless spin. 

To perform hyperboloidal slicing, we define \cite{Zenginoglu:2011jz,PanossoMacedo:2019npm, Ripley:2022ypi}
\begin{equation}
F(r)=2r+4M\log \left(\frac{r}{M}\right), 
\end{equation}
and the height function $H(r)$, 
\begin{equation}
H(r)=F(r)-r_*. 
\end{equation}
With $F(r)$ and $H(r)$, we can further define a quantity $\tau$ as 
\begin{equation}
\begin{split}
\tau&=v-F(r)=t-H(r). 
\end{split}
\end{equation}
In this slicing, we can write the Kerr metric as
\begin{equation}
\begin{split}
d\bar{s}^2={}&-d\tau^2
+2(1-b)d\tau\,dr+b(2-b)dr^2 \nonumber\\
&-2Ma(1-\chi^2)dr\,d\phi
+\frac{\Sigma}{1-\chi^2}d\chi^2 \nonumber\\
&+(r^2+M^2a^2)(1-\chi^2)d\phi^2 \nonumber\\
&+\frac{2Mr}{\Sigma}
\left[d\tau+b\,dr-Ma(1-\chi^2)d\phi\right]^2.
\end{split}\label{eq:metrics_hyperboloidal_kerr}
\end{equation}
where $b(r)=F'(r)=2+4M/r$ and $\Sigma = r^2 + M^2 a^2 \chi^2$. 
For completeness, we also denote $\Delta = (r-r_+)(r-r_-)$. 

\subsection{Linearized Einstein equations and perturbation ansatz}

Black-hole spacetime is governed by the Einstein equation, 
\begin{equation}\label{eq:EE}
G_{\mu \nu} = R_{\mu \nu} - \frac{1}{2} g_{\mu \nu} R = 8 \pi T_{\mu \nu}. 
\end{equation}
When the Kerr black hole is perturbed, 
\begin{equation}
g_{\mu\nu}=\bar g_{\mu\nu}+\varepsilon h_{\mu\nu}
+O(\varepsilon^2), 
\end{equation}
where $\bar g_{\mu\nu}$ is the Kerr metric, and $h_{\mu\nu}$ denotes the metric perturbations. 
All quantities with an overbar are computed with respect to the background $\bar g_{\mu\nu}$. 
On the vacuum background, the equations to first order in $\varepsilon$ are \cite{Barack:2005nr,Dolan:2021ijg}
\begin{equation}
\begin{split}
G^{(1)}_{\mu \nu} = &{}-\frac{1}{2} \bar{\Box} h_{\mu \nu} - \bar{R}_{\mu \alpha \nu \beta} h^{\alpha \beta} + \frac{1}{4} \bar{g}_{\mu \nu} \bar{\Box}h \\
 & +\bar\nabla_{(\mu}C_{\nu)} - \frac{1}{2}\bar{g}_{\mu \nu} \bar\nabla^{\alpha}C_{\alpha} \\
 = & ~0, 
\end{split}\label{eq:linearized_EE}
\end{equation}
where $\bar{\Box}$ is the tensorial d'Alembert operator, $h=\bar{g}^{\mu \nu} h_{\mu \nu}$, and 
\begin{equation}
\begin{split}
 C_\nu &=\bar\nabla^\mu h_{\mu\nu}-\frac12\bar\nabla_\nu h
\end{split}
\end{equation}
is the constraint vector. 

Quasinormal modes are metric perturbations\footnote{Strictly speaking, quasinormal modes also refer to other types of perturbations, but only metric perturbations are considered in this work.} that are purely ingoing at the event horizon and purely outgoing at future null infinity. 
In hyperboloidal slicing, these boundary conditions can be encapsulated using the following asymptotic factor, 
\begin{equation}
\begin{split}
A(r)&=e^{-i\omega\tau+im\varphi}\\
    &=e^{-i\omega t+im\phi}e^{i\omega H(r)+im \psi(r)} .
\end{split}
\end{equation}
ANear the event horizon, where $r\sim r_+$, 
\begin{equation}
\begin{split}
A(r)&\propto e^{-i\omega v+im\varphi} \\
& \propto e^{-i\omega t+im\phi} \left(\frac{r-r_+}{M}\right)^{-i\frac{\omega-m\Omega_{\rm H}}{2\kappa}}, 
\end{split}
\end{equation}
which is ingoing. 
at future null infinity, as $r \rightarrow + \infty$, 
\begin{equation}
\begin{split}
A(r)&\propto e^{i\omega (r-t)}\left(\frac{r}{M}\right)^{2iM \omega}\left[1+O\left(\frac{M}r{}\right)\right], 
\end{split}
\end{equation}
which is asymptotic to an outgoing wave. 

\subsection{Gauges and their enforcement}
\label{subsec:metrics_ansatz}

To solve Eq.~\eqref{eq:linearized_EE} one needs to impose gauge conditions. 

\subsubsection{Regge--Wheeler gauge}

In the Regge-Wheeler gauge \cite{Regge:1957td}, four gauge conditions are imposed on the metric perturbations, leaving six independent metric functions.
The implementation of the Regge-Wheeler gauge in the original version of METRICS has been detailed in \cite{Chung:2023wkd}. 
Thus only the necessary details are recapped here. 
In the extended version of METRICS, the Regge-Wheeler gauge is enforced in the
hyperboloidal coordinates. 
Let $\gamma_{AB}$ and $D_A$ denote the unit-sphere metric and connection, where $A$ denotes an angular index. 
Define
\begin{align}
 X_\chi[f]&=\frac{im}{1-\chi^2}f,&
 X_\varphi[f]&=-(1-\chi^2)\partial_\chi f ,
 \label{eq:metrics_axial1form}
\end{align}
so that $D^AX_A[f]=0$ when the azimuthal Fourier factor is included. 
After removal of the asymptotic factor $A(r)$, and transforming from Boyer-Lindquist coordinates to the hyperboloidal coordinates, we have
\begin{equation}
\begin{aligned}
 h^{(\tau)}_{\tau\tau}/A(r)&=C,\\
 h^{(\tau)}_{\tau r}/A(r)&=B_\tau,\\
 h^{(\tau)}_{rr}/A(r)&=D_\tau,\\
 h^{(\tau)}_{AB}/A(r)&=K_{\rm RW}\gamma_{AB},\\
 h^{(\tau)}_{\tau A}/A(r)&=X_A[P],\\
 h^{(\tau)}_{rA}/A(r)&=X_A[W]-\psi_rK_{\rm RW} k_A .
\end{aligned}
 \label{eq:metrics_rw_pullback}
\end{equation}
Here, $B$ and $D$ denote the Boyer-Lindquist amplitudes of $h_{tr}$ and $h_{rr}$, respectively,
after removing the common phase.
We also define $\psi_r\equiv d\psi/dr=Ma/\Delta$ and $W\equiv Q+H'(r)P$, where $Q$ is the Boyer-Lindquist axial potential of $h_{rA}$, $k_A=(1-\chi^2)\,\delta_A^{\varphi}$ and
\begin{align}
 B_\tau &=B+\eta C-\psi_rX_\varphi[P],\\
 D_\tau &=D+2\eta B+\eta^2 C-2\psi_rX_\varphi[W]
                 +\psi_r^2K_{\rm RW}(1-\chi^2) .
\end{align}

We parameterize the six independent functions as
\begin{equation}
 \begin{pmatrix}
 C\\ B_\tau\\ D_\tau\\ K_{\rm RW}\\ P\\ W
 \end{pmatrix}
 =
 \begin{pmatrix}
 r f_0\\ f_1/(r-r_+)\\ f_2/(r-r_+)^2\\ r^2 f_3\\
 r f_4\\ r f_5/(r-r_+)
 \end{pmatrix},
 \label{eq:metrics_rw_weights}
\end{equation}
where the $f_i=f_i(y,\chi)$ are the spectral amplitudes. 
These weights accommodate the powers of the components of metric perturbations: at infinity they scale as $(r,r^{-1},r^{-2},r^2,r,1)$, and at the horizon they admit simple and double poles in radial components.

\subsubsection{Harmonic gauge}

In the harmonic gauge, metric perturbations are characterized by 10 unknowns, and satisfy the constraint equations
\begin{equation}\label{eq:harmonic_gauge_condition}
C_{\mu} = 0. 
\end{equation}
In this gauge and using the coordinates $x^{\mu} = (v,r,\chi,\varphi)$, we express $h_{\mu \nu}$ as 
\begin{equation}
 h_{\mu \nu} =\frac{A(r)}{r}\,l_{\mu} l_{\nu} u_{\mu \nu}(r,\chi) \qquad\text{(no sum over $\mu,\nu$)}, 
 \label{eq:metrics_harmonic_ansatz}
\end{equation}
where
\begin{equation}
l_{\mu}=\left(1,1,\frac{r}{\sqrt{1-\chi^2}},r \sqrt{1-\chi^2} \right).
 \label{eq:metrics_frame}
\end{equation}
The $l_{\mu}$ are coordinate scale factors introduced to remove the different radial and polar powers associated with covariant angular indices. 
The $l_\mu$ are component-dependent scale factors rather than the components of a covector or a tetrad.
The ten functions $u_{\mu \nu}=u_{\nu \mu}$ are finite functions which will be spectrally expanded. 
The factor $1/r$ describes the radiative falloff in these scaled components.

The metric perturbations in ingoing Kerr coordinates can be transformed into hyperboloidal coordinates as
\begin{equation}
 h^{(\tau)}=\mathsf J_v^{\mathsf T}h^{(v)}\mathsf J_v
 \label{eq:metrics_harmonic_pullback}
\end{equation}
where $\mathsf J_v$ is the Jacobian 
\begin{equation}
 \mathsf J_v=\frac{\partial(v,r,\theta,\varphi)}
                    {\partial(\tau,r,\theta,\varphi)}
 =\begin{pmatrix}
 1&b&0&0\\
 0&1&0&0\\
 0&0&1&0\\
 0&0&0&1
 \end{pmatrix}.
\end{equation}
Thus, for example,
\begin{align}
 h^{(\tau)}_{\tau r}&=h^{(v)}_{vr}+b h^{(v)}_{vv},\\
 h^{(\tau)}_{rr}&=h^{(v)}_{rr}+2b h^{(v)}_{vr}
                         +b^2h^{(v)}_{vv},\\
 h^{(\tau)}_{rA}&=h^{(v)}_{rA}+b h^{(v)}_{vA},
\end{align}
where $A$ denotes an angular index. 
The remaining components follow from Eq.~\eqref{eq:metrics_harmonic_pullback}. 
This distinction between the slicing and the tensor basis permits us to evaluate the reduced Einstein operator using analytic ingoing Kerr geometry. 
In that basis, Eq.~\eqref{eq:metrics_harmonic_ansatz} contains the radial factor $e^{i\omega F(r)}/r$ multiplying $e^{-i\omega v+im\varphi}$.

\subsubsection{Enforcement of the harmonic gauge}

To obtain quasinormal-mode solutions in the harmonic gauge, we do not explicitly enforce the gauge conditions $C_{\mu} = 0$. 
Instead, we solve the following reduced tensor wave equations
\begin{equation}\label{eq:reduced_wave_eqn}
\bar{\Box}h_{\mu\nu} + 2\bar{R}_{\mu\alpha\nu\beta}h^{\alpha\beta} = 0, 
\end{equation}
by first ignoring the gauge condition. 
After obtaining a nontrivial solution, we independently verify whether the harmonic gauge conditions $C_\mu=0$ are satisfied.

To see why this procedure is justified, we first note that a solution of the reduced tensor wave equations necessarily satisfies $\bar{\Box} h = 0$. 
Contracting Eq.~\eqref{eq:reduced_wave_eqn} with $\bar{g}^{\mu\nu}$ and using the metric compatibility condition $\bar{\nabla}_{\rho}\bar{g}^{\mu\nu}=0$, we obtain
\begin{align}
    0
    &= \bar{g}^{\mu\nu}
    \left(
        \bar{\Box}h_{\mu\nu}
        + 2\bar{R}_{\mu\alpha\nu\beta}h^{\alpha\beta}
    \right) \nonumber \\
    &= \bar{\Box}h
    + 2\bar{R}_{\alpha\beta}h^{\alpha\beta}
    = \bar{\Box}h,
\end{align}
where the last equality follows from the fact that the  Kerr metric satisfies $R_{\mu \nu} = 0$. 
Hence, the trace of the metric perturbations satisfies $\bar{\Box}h=0$, independently of whether the harmonic gauge conditions are satisfied.

For any solution to the reduced tensor wave equations, the linearized Einstein equations reduce to
\begin{equation}
    G_{\mu\nu}^{(1)}
    = \bar{\nabla}_{(\mu}C_{\nu)}
    - \frac{1}{2}\bar{g}_{\mu\nu}
    \bar{\nabla}^{\alpha}C_{\alpha}.
\end{equation}
On a Ricci-flat background, the linearized contracted Bianchi identity yields
\begin{align}
    0
    &= \bar{\nabla}^{\mu}G_{\mu\nu}^{(1)}
    \nonumber \\
    &= \frac{1}{2}
    \left(
        \bar{\Box}C_{\nu}
        + \bar{\nabla}^{\mu}\bar{\nabla}_{\nu}C_{\mu}
        - \bar{\nabla}_{\nu}\bar{\nabla}^{\mu}C_{\mu}
    \right) \nonumber \\
    &= \frac{1}{2}
    \left(
        \bar{\Box}C_{\nu}
        + \bar{R}_{\nu\mu}C^{\mu}
    \right)
    = \frac{1}{2}\bar{\Box}C_{\nu},
\end{align}
where we have used the commutation relation for covariant derivatives and the Ricci-flatness of the background. 
Consequently, the gauge constraint $C_{\mu}$ satisfies the homogeneous covariant wave equation, 
\begin{equation}
\bar{\Box}C_{\mu}=0. 
\end{equation}
This does not, however, guarantee that $C_{\mu}$ vanishes. 
The harmonic gauge conditions must therefore be independently verified for the solutions obtained from the reduced system.
The detailed procedures of verifying the harmonic gauge conditions will be explained in Sec.~\ref{sec:checks}. 

\subsection{Applicability to modified gravity theories}

We conclude this section by discussing the applicability of the hyperboloidal formulation to modified gravity theories.

Tests of General Relativity with gravitational-wave detection often require computations of black-hole quasinormal modes in beyond General-Relativity couplings. 
These couplings modify the background spacetime, which in turn alters the asymptotic behavior of the field perturbations.
For the class of theories considered in~\cite{Chung:2024vaf, Chung:2025gyg}, we generalize the coordinate transformation by defining
\begin{equation}
\begin{split}
    r_* = & \left(1+\frac{1}{2}\zeta H_3^{(0)}\right)r +2\log\left(\frac{r-r_-}{M}\right) \\
    & +\frac{1}{2\kappa}
    \log\left(\frac{r-r_+}{r-r_-}\right),\\
    \psi(r) = &
    \frac{\Omega_{\rm H}}{2\kappa}
    \log\left(\frac{r-r_+}{r-r_-}\right),\\
    F(r) =&
    \left(2+\zeta H_3^{(0)}\right)r+4M\log \left(\frac{r}{M}\right),
\end{split}
\end{equation}
where $\kappa$ and $\Omega_{\rm H}$ are the surface gravity and horizon angular velocity of the modified black hole, respectively. 
Here, $\zeta=(\ell/M)^p$ is the dimensionless coupling parameter, $\ell$ is the coupling length scale, $p$ is an integer that depends on the theory, and $H_3^{(0)}$ is the asymptotic value of the metric deformation function $H_3$ defined in~\cite{Chung:2024vaf, Cano:2019ore}.

To leading order in $\zeta$, these definitions reproduce the asymptotic phases of the massless field perturbations at the event horizon and spatial infinity derived in~\cite{Chung:2024vaf}, and recover the coordinate transformation adopted in this work in the General-Relativity limit.
They thus provide a starting point for extending the hyperboloidal formulation to modified gravity theories.
Such an extension requires verifying the spacelike nature of the resulting hypersurfaces and the asymptotic regularity of the rescaled perturbations.

\section{Spectral methods and numerical implementation}
\label{sec:metrics_numerics}

\subsection{Spectral expansion}
\label{subsec:metrics_spectral}

The essence of numerical implementation of METRICS is to apply spectral methods to solve the linearized Einstein equations in both gauges. 
To this end, we first define a compactified radial coordinate $y$, 
\begin{equation}
y=\frac{r_+}{r}, 
\end{equation}
The computational domain is therefore $0\leq y\leq1$, with the event horizon at $y=1$ and spatial infinity at $y=0$.

We perform spectral expansions using the product basis of the Chebyshev polynomials of the first kind in the compact radial coordinate, $T_p(2y-1)$, and angular functions adapted to the tensor components. 
We denote the maximum radial degree by $N_y$ and the maximum angular offset by $N_\chi$, where $k=\ell'-m$ and $\ell'$ labels the basis multipole. 
In this work, we consider modes with $m\geq2$.
Define the real angular factors
\begin{align}
 Y_{ks}(\chi)={}&\mathcal N_{ks}(1-\chi)^{(m+s)/2}(1+\chi)^{(m-s)/2}\\
 &{}\times P_k^{(m+s,m-s)}(\chi),
 \label{eq:metrics_jacobi}
\end{align}
where $N_{ks}$ is the normalization factor, given by \cite{DLMF} 
\begin{align}
 \mathcal N_{ks}^2={}&
 \frac{(2k+2m+1)k!\,(k+2m)!}
 {2^{2m+1}(k+m+s)!\,(k+m-s)!}, 
 \label{eq:metrics_jacobi}
\end{align}
$P_k^{(\alpha,\beta)}$ is a Jacobi polynomial, and $s$ denotes the spin weight of the angular channel. 
In the adopted phase convention
\begin{equation}
\int_{-1}^1Y_{ks}(\chi)Y_{k's}(\chi)d\chi=\delta_{kk'}. 
\end{equation}
For $s=0$ these functions are proportional to associated Legendre functions of degree $m+k$ and order $m$. 
For $s\ne0$ they are the angular factors of spin-weighted spherical harmonics. 

The Kerr background is invariant under equatorial reflection, $\theta\rightarrow\pi-\theta$, or equivalently, $\chi\rightarrow-\chi$. 
For tensor fields, the reflection operator also accounts for the transformation of the tensor indices.
We classify the metric perturbations into the axial and polar sectors according to their properties upon reflection, 
\begin{equation}
\hat{\text{P}} h_{\mu \nu} = \eta h_{\mu \nu}, 
\end{equation}
where $\hat{\mathrm{P}}$ is the equatorial-reflection operator such that $\hat{\mathrm{P}} f(\chi, \phi) = f(-\chi, \phi)$, and $\eta=\pm1$ is the reflection eigenvalue. 
From Eq.~\eqref{eq:metrics_jacobi}, we have
\begin{equation}
    Y_{ks}(-\chi)=(-1)^kY_{k,-s}(\chi).
\end{equation}
For a mode $(n,\ell,m)$, the polar-led and axial-led sectors have 
\begin{equation}
    \eta_{\rm polar}=(-1)^{\ell-m},
    \qquad
    \eta_{\rm axial}=-\eta_{\rm polar}. 
    \label{eq:metrics_parities}
\end{equation}
At nonzero spin, these sectors contain both polar and axial perturbations but reduce to their respective parity sectors in the Schwarzschild limit.

In the Regge-Wheeler gauge, we expand the six unknowns as
\begin{equation}
    f_i(y,\chi)=
    \sum_{p=0}^{N_y}\sum_{k\in I_i}
    c_{pik}T_p(2y-1)Y_{k0}(\chi),
    \label{eq:metrics_rw_expansion}
\end{equation}
where $I_i$ contains the angular orders $0\leq k\leq N_\chi$ satisfying
\begin{equation}
    (-1)^k=
    \begin{cases}
        \eta, & i=0,1,2,3,\\
        -\eta, & i=4,5.
    \end{cases}
\end{equation}
The opposite reflection eigenvalue for the last two potentials arises because the corresponding components of metric perturbations change sign under equatorial reflection.
For $N_\chi=2K-1$, there are $6K$ independent angular coefficients per radial degree.

In the harmonic gauge, we introduce the complex component basis
\begin{equation}
    q_0=e_0,\quad q_1=e_1,\quad
    q_\pm=\frac{e_\theta\mp i e_\varphi}{\sqrt{2}},
\end{equation}
where $e_i$ are the unit basis covectors in the scaled component space of Eq.~\eqref{eq:metrics_harmonic_ansatz}.
The symmetric products
\begin{equation}
    E_{ij}=
    \frac{q_i\otimes q_j+q_j\otimes q_i}
    {\sqrt{2(1+\delta_{ij})}}
\end{equation}
carry spin weights $s=0,\pm1,\pm2$.
Under equatorial reflection, $q_\pm\rightarrow-q_\mp$, while $q_0$ and $q_1$ remain unchanged. 
Combining this transformation with that of $Y_{ks}$, we construct tensor basis functions with reflection eigenvalue $\eta$ as
\begin{equation}
    \mathbb{Y}_{\lambda}^{(\eta)}(\chi)=
    \begin{cases}
        E_0Y_{k0}(\chi), & s=0, \\[3pt]
        \dfrac{
            E_sY_{ks}(\chi)
            +\eta(-1)^{k+s}E_{-s}Y_{k,-s}(\chi)
        }{\sqrt{2}}, & s=1,2,
    \end{cases}
    \label{eq:metrics_tensory}
\end{equation}
where $E_s$ and $E_{-s}$ denote the corresponding tensor basis elements of opposite spin weights.
For the spin-zero channels, only angular orders satisfying $(-1)^k=\eta$ are retained.
Here, $\lambda$ labels the independent angular tensor basis functions.
We then expand the scaled metric perturbations as
\begin{equation}
    u_{\mu \nu}(y,\chi)=
    \sum_{p=0}^{N_y}\sum_\lambda
    c_{p\lambda}T_p(2y-1)
    [\mathbb{Y}_{\lambda}^{(\eta)}(\chi)]_{\mu \nu}.
    \label{eq:metrics_harmonic_expansion}
\end{equation}
For $N_\chi=2K-1$, there are $10K$ independent angular coefficients per radial degree in either reflection sector.

In both gauges, we retain radial degrees up to $N_y$ and angular orders up to $N_\chi$, corresponding to a maximum basis multipole $\ell_{\max}=m+N_\chi$. 
Thus, equal values of $(N_y,N_\chi)$ correspond to matching spectral cutoffs, but not necessarily identical trial spaces or matrix dimensions. 
Higher multipoles may arise in the reconstructed metric perturbations through multiplication by the background-dependent factors.
For convergence tests involving both even and odd values of $N_\chi$, we retain exactly the angular orders $k\leq N_\chi$ in both the trial and test spaces.

\subsection{Construction of the eigenvalue problem}

We discretize the perturbation equations using Chebyshev collocation in the radial direction and Galerkin projection in the angular direction. 
The radial collocation points are chosen to be the roots of the Chebyshev polynomial $T_{N_y+1}$, mapped onto the compactified radial domain,
\begin{equation}
    y_I=\frac{1}{2}\left[
        1+\cos\left(\frac{(I+1/2)\pi}{N_y+1}\right)
    \right],
    \quad I=0,\ldots,N_y.
    \label{eq:metrics_radialnodes}
\end{equation}
Radial derivatives are evaluated using the Chebyshev differentiation matrices, whereas angular derivatives are evaluated analytically from the angular basis functions.

Unlike the original implementation of METRICS, we do not derive the perturbation equations symbolically.
Instead, we construct the background metric and its derivatives symbolically and assemble the perturbation operators numerically at the radial collocation and angular quadrature points.
For both gauge formulations, we project the perturbation equations onto the tensor basis of Eq.~\eqref{eq:metrics_tensory}. 
To improve numerical conditioning, we apply radial and component-dependent weights to the equations. 
Specifically, we project
\begin{equation}
    \frac{r\Sigma}{l_{\mu} l_{\nu} A(r)} (\mathcal{L}h)^{(v)}_{\mu \nu}
\end{equation}
in the harmonic gauge, and
\begin{equation}
    \frac{(1-y)^4}{l_{\mu} l_{\nu} r A(r)}
    \delta G^{(\tau)}_{\mu \nu}
\end{equation}
in the Regge-Wheeler gauge. 
Here $\mathcal{L}h$ represents the left-hand side of the reduced tensorial wave equations [Eq.~\eqref{eq:reduced_wave_eqn}] in the $(v, r, \chi, \phi)$ coordinate, and $\delta G^{(\tau)}_{\mu \nu}$ denotes the linearized Einstein tensor in the hyperboloidal coordinate. 
The additional factor $(1-y)^4$ in the latter regularizes the radial behavior of the equations near the horizon and is nonzero at all interior collocation points.
The angular projections are evaluated using Gauss-Legendre quadrature with $Q$ nodes and the Frobenius inner product in the scaled tensor component space.

After discretization, the linearized Einstein equations in both gauges are transformed into a quadratic eigenvalue problem of the following form, 
\begin{equation}
    \mathsf M(\omega)\mathbf{x}
    =
    \left(
        \mathsf M_0+\omega\mathsf M_1+\omega^2\mathsf M_2
    \right)\mathbf{x}
    =0,
    \label{eq:metrics_pencil}
\end{equation}
where $\mathbf{x}$ contains the unknown spectral coefficients evaluated at the radial collocation points.
The quadratic dependence on $\omega$ follows from the second-order nature of the perturbation equations and the linear dependence of the logarithmic derivatives of the asymptotic factors on $\omega$.
The frequency-independent matrices $\mathsf M_0$, $\mathsf M_1$, and $\mathsf M_2$ are constructed by evaluating the discretized operators at $\omega=0,\pm1$.

For an angular truncation $N_\chi=2K-1$, $\mathsf M(\omega), \mathsf M_{0}, \mathsf M_1$ and $\mathsf M_2$ are rectangular matrices with $10K(N_y+1)$ rows and $6K(N_y+1)$ columns in the Regge-Wheeler gauge, but they are square matrices of order $10K(N_y+1)$ in the harmonic gauge. 
In the former, we retain all ten components of the linearized Einstein equations, without eliminating the redundant equations associated with the Bianchi identities.

\subsection{Initialization and Newton iteration}

We solve Eq.~\eqref{eq:metrics_pencil} using the Newton-Raphson method. 
In the Regge-Wheeler gauge, we initialize the solution by setting the $k=\ell-m$ coefficient of $f_0$ for polar-led modes or $f_4$ for axial-led modes to unity at the radial node nearest $y=1/2$.
The remaining coefficients are determined by weighted linear least squares at the initial frequency $\omega_0$.
In the harmonic gauge, we set the constant radial coefficient of the spin-two basis function with $k=\ell-m$ to unity, while all other independent coefficients are set to zero.
In both gauges, we normalize the initial solution by setting the component of $\mathbf{x}$ with the largest magnitude to unity, as in \cite{Chung:2023wkd}, and hold this component fixed throughout the Newton-Raphson iterations.

At each iteration, we linearize Eq.~\eqref{eq:metrics_pencil} to obtain
\begin{equation}
    \mathsf M(\omega)\delta\mathbf{x}
    +\left[
        (\mathsf M_1+2\omega\mathsf M_2)\mathbf{x}
    \right]\delta\omega
    =-\mathsf M(\omega)\mathbf{x},
    \label{eq:metrics_newton}
\end{equation}
with $\delta x_b=0$.
We replace column $b$ of $\mathsf M(\omega)$ with $\partial_\omega\mathsf M(\omega)\mathbf{x}$ to construct
the Jacobian matrix $\mathsf J_b$.
Defining a vector $\mathbf{z}$ such that $z_b=\delta\omega$ and $z_j=\delta x_j$ for $j\neq b$, we express the Newton-Raphson equations as
\begin{equation}
    \mathsf J_b(\omega^{(n)},\mathbf{x}^{(n)})
    \mathbf{z}^{(n)}
    =-\mathsf M(\omega^{(n)})\mathbf{x}^{(n)},
    \label{eq:Newton_method}
\end{equation}
where $n$ denotes the iteration number.
The solution is updated according to
\begin{align}
    \omega^{(n+1)}&=\omega^{(n)}+\delta\omega^{(n)},\\
    \mathbf{x}^{(n+1)}&=\mathbf{x}^{(n)}
    +\delta\mathbf{x}^{(n)}.
\end{align}

METRICS employs different linear solvers depending on the gauge. 
In the Regge-Wheeler gauge, the rectangular Newton system is solved using weighted least squares. 
The diagonal weights are determined by the reciprocals of the maximum absolute entries of the corresponding rows of $\mathsf M(\omega_0)$ and remain fixed throughout the iterations. 
We employ column equilibration and a rank-revealing QR factorization.
In the harmonic gauge, $\mathsf J_b$ is square and the linear system is solved directly using row equilibration and LU factorization with pivoting.
The iterations are repeated until convergence.

As in the original implementation~\cite{Chung:2023wkd}, the overtone number $n$ does not enter the metric differential operator; it identifies the intended root. 
We supply approximate frequencies close to the desired branch and, where available, eigenfunctions from a nearby spin or a preceding resolution. 
In the spin comparison, the starting frequencies of the baseline sweep are rounded to four decimal places from the independent Teukolsky continued-fraction calculation. 
Subsequent refinements use the previous metric solution and its own frequency as the starting point.
The reference value is not imposed at any stage of the Newton solve.
The spin and resolution can also be continued from an accepted metric solution, preserving its reflection sector and angular labels.

For the reported comparisons we use double precision to solve for the frequencies and metric perturbations in the Regge-Wheeler gauge and mixed precision for the harmonic gauge, in which the local operator and residuals are evaluated in extended precision while the dense LU factorization and stored spectral coefficients are in double precision. 
We terminate the Newton iterations when
\begin{align}
 M|\delta\omega|&<\epsilon,\\
 \|\delta\mathbf x\|_\infty
 &<\max(10^3\epsilon,5\times10^{-13})\nonumber\\
 &\qquad\times\max(1,\|\mathbf x\|_\infty),
 \label{eq:metrics_stopping}
\end{align}
with $\epsilon=2\times10^{-12}$ for the results below. 
For the harmonic solver these tests are applied after at least two Newton steps. 
Small updates do not establish spectral convergence or physical validity by themselves, particularly for a rectangular least-squares problem with a nonzero final residual.

\subsection{Independent field-equation diagnostics}
\label{sec:checks}

After obtaining a numerical solution, we reconstruct $h_{\mu\nu}$ and its first and second partial derivatives, differentiating the full phase and component weights before removing the common phase.
We evaluate $G^{(1)}_{\mu\nu}$ and (in the harmonic gauge) $C_\nu$ independently of the projected wave operator on an off-grid exterior quadrature grid. 
We define, without implying summations, 
\begin{align}
 h^{\rm sc}_{\mu \nu}&=\frac{h^{(v)}_{\mu \nu}}{A(r) l_{\mu} l_{\nu}},&
 E^{\rm sc}_{\mu \nu}&=\frac{\delta G^{(v)}_{\mu \nu}}{A(r) l_{\mu} l_{\nu}},&
 C^{\rm sc}_{\mu} &=\frac{C^{(v)}_{\mu}}{A(r) l_{\mu}}.
\end{align}
On a compact exterior interval $y\in[y_a,y_b]\subset(0,1)$, we define the diagnostic norm of a scaled array $Z$ by
\begin{equation}
 \|Z\|^2=\int_{y_a}^{y_b}dy\int_{-1}^{1}d\chi
                   \sum_{\text{components}}|Z|^2 ,
\end{equation}
where all tensor entries are included in the component sum. 
The relative Einstein and harmonic defects are
\begin{equation}
 \epsilon_G=M^2\frac{\|E^{\rm sc}\|}{\|h^{\rm sc}\|},\qquad
 \epsilon_C=M\frac{\|C^{\rm sc}\|}{\|h^{\rm sc}\|}.
 \label{eq:metrics_diagnostic_norms}
\end{equation}
These norms are computed with Gauss-Legendre quadrature and the compact-coordinate measure $dy\,d\chi$ (with $y_a=0.01$, $y_b=0.99$ in the reported checks). 
They are normalization-independent in the adopted scaled ingoing basis, not invariant proper-volume norms or
uniform bounds on the whole exterior. 
We also independently check the quasinormal-mode frequency and curvature convergence by solving the Teukolsky equation using the continued-fraction method \cite{Leaver:1985ax} (see Sec.~\ref{sec:numerical_results}). 
In this way, the choice of gauge, the accuracy of the discretized equations, and the physical identification
of the eigenmode are tested separately.

\begin{figure*}[tp!]
\centering  
\includegraphics[width=0.47\linewidth]{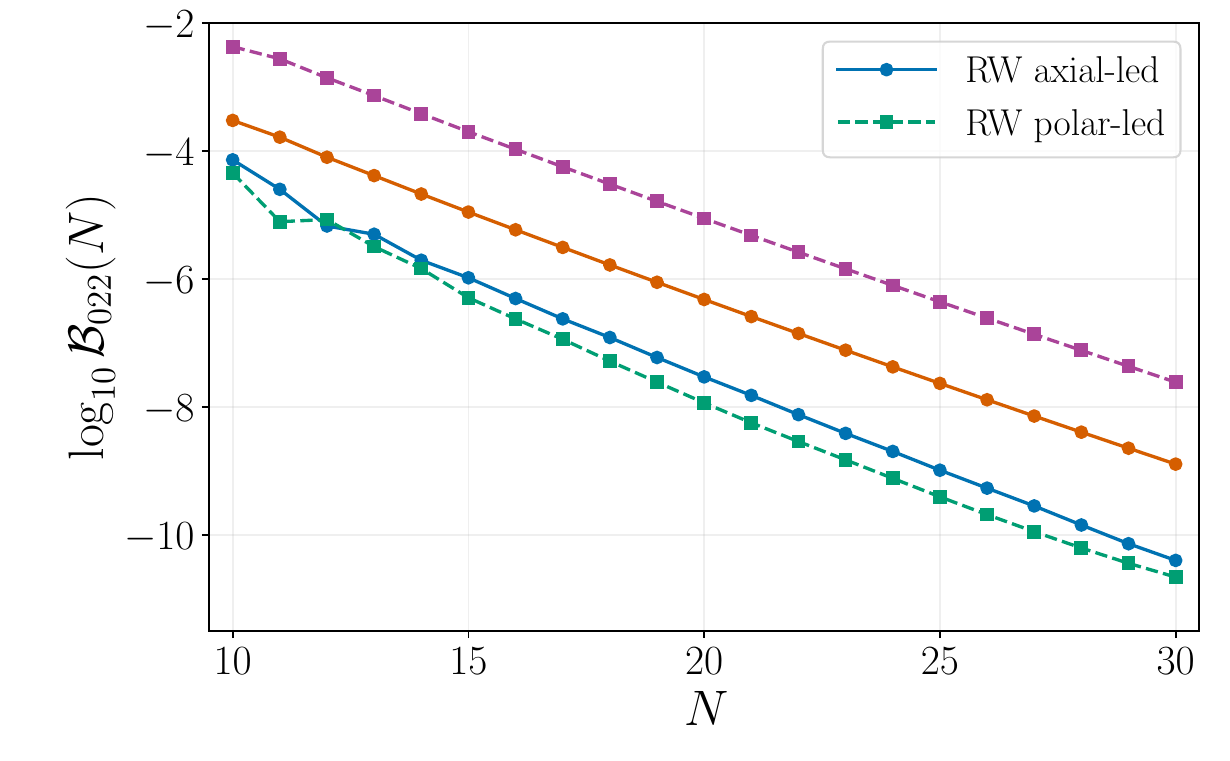}
\includegraphics[width=0.47\linewidth]{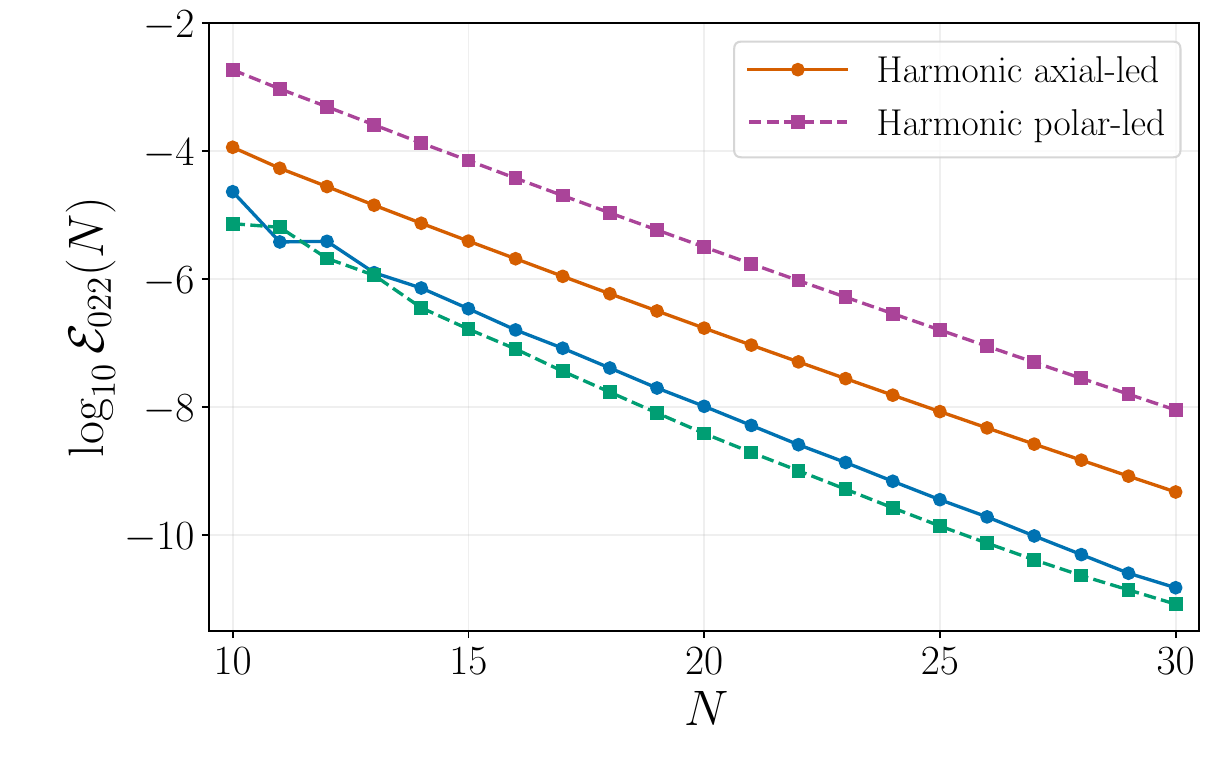}
\caption{Backward modulus differences (left) and absolute frequency errors relative to the continued-fraction solution (right) for the axial-led and polar-led 022 modes of a Kerr black hole with dimensionless spin $a=0.95$, computed using METRICS in the Regge-Wheeler and harmonic gauges.
Both quantities are shown as functions of the spectral order $N=N_y=N_\chi$, with the angular quadrature order fixed at $Q=40$.
The approximately linear decreases in their base-10 logarithms are consistent with exponential spectral convergence over the resolutions investigated.
}
\label{fig:BWD_a_095}
\end{figure*}

\subsection{Harmonic gauge constraint verification}

We revisit the reason why the harmonic gauge conditions need not be explicitly imposed in the construction of the eigenvalue problem. 
Given the metric perturbation ansatz in Eq.~\eqref{eq:metrics_harmonic_ansatz}, the corresponding gauge constraint takes the form
\begin{equation}
    C_\mu=e^{-i\omega\tau+im\varphi}c_\mu(r,\chi).
\end{equation}
Upon spectral discretization, the covariant wave equation $\bar{\Box}C_\mu=0$ can be represented as
\begin{equation}
    \mathsf V(\omega)\mathbf{c}=\mathbf{0},
\end{equation}
where $\mathbf{c}$ denotes the spectral coefficients of the appropriately regularized constraint functions.

Since $C_\mu$ and $h_{\mu\nu}$ share the same frequency $\omega$, there are two possibilities at an eigenfrequency of the reduced tensor wave equations:
\begin{align}
    \ker\mathsf V(\omega)&=\{\mathbf{0}\},
    \\
    \ker\mathsf V(\omega)&\neq\{\mathbf{0}\}.
\end{align}
In the former case, $\mathbf{c}$ must vanish. 
In the latter, nonzero gauge constraints may exist. 
Since the spectra of the tensor and covector wave operators are not guaranteed to be disjoint, the harmonic gauge conditions are not automatically satisfied by every solution of the reduced system.

Rather than constructing $\mathsf V(\omega)$ explicitly, we evaluate $C_\mu$ directly from the reconstructed metric perturbations and verify that the harmonic gauge conditions are satisfied within numerical accuracy.

\section{Numerical Results}
\label{sec:numerical_results}

\subsection{Spectral convergence}

To assess the spectral convergence of the METRICS solutions, we first compute the fundamental quadrupolar mode $(n,\ell,m)=(0,2,2)$ of a Kerr black hole with $a=0.95$ at successive truncation orders $N_y=N_\chi=N$, fixing the angular quadrature order at 40.
In our numerical calculations, we set $M=1$.

The left panel of Fig.~\ref{fig:BWD_a_095} shows the base-10 logarithms of the backward modulus difference
\begin{equation}
\mathcal{B}_{022}(N) = \left|M\omega_{022}(N)-M\omega_{022}(N-1)\right|,
\end{equation}
for both axial-led and polar-led perturbations in the Regge-Wheeler and harmonic gauges.
Observe that, for all four sequences, $\log_{10}\mathcal{B}_{022}$ decreases approximately linearly with $N$ over the interval $10\leq N\leq30$, indicating exponential convergence over the resolutions investigated as expected for spectral methods.

To verify that the frequencies converge to the expected Kerr quasinormal frequency, we compare them against the frequencies obtained by solving the Teukolsky equation using the continued-fraction method \cite{Leaver:1985ax}. 
The right panel of Fig.~\ref{fig:BWD_a_095} shows the base-10 logarithms of the absolute error of the quasinormal-mode frequency 
\begin{equation}
\mathcal{E}_{022}(N) =  \left|M\omega_{022}(N)-M\omega_{022}^{\mathrm{T}}\right|,
\end{equation}
where $\omega_{022}^{\mathrm{T}}$ is the frequency computed by solving the Teukolsky equation using the continued-fraction method.
Observe that $\log_{10}\mathcal{E}_{022}$ also decreases approximately linearly as $N$ increases, mirroring the trend of $\log_{10} \mathcal{B}_{022}$. 
Furthermore, both axial-led and polar-led frequencies in each gauge approach the same Teukolsky frequency. 
At $N=30$, the absolute frequency errors are $1.5\times10^{-11}$ and $8.3\times10^{-12}$ for the axial-led and polar-led modes in the Regge-Wheeler gauge, and $4.7\times10^{-10}$ and $8.9\times10^{-9}$ in the harmonic gauge, respectively. 
These small absolute errors indicate that the extended version of METRICS can accurately compute the quasinormal-mode frequencies even for rapidly rotating black holes. 

\subsection{Enforcement of the harmonic gauge conditions}

\begin{figure}
    \centering
    \includegraphics[width=\columnwidth]{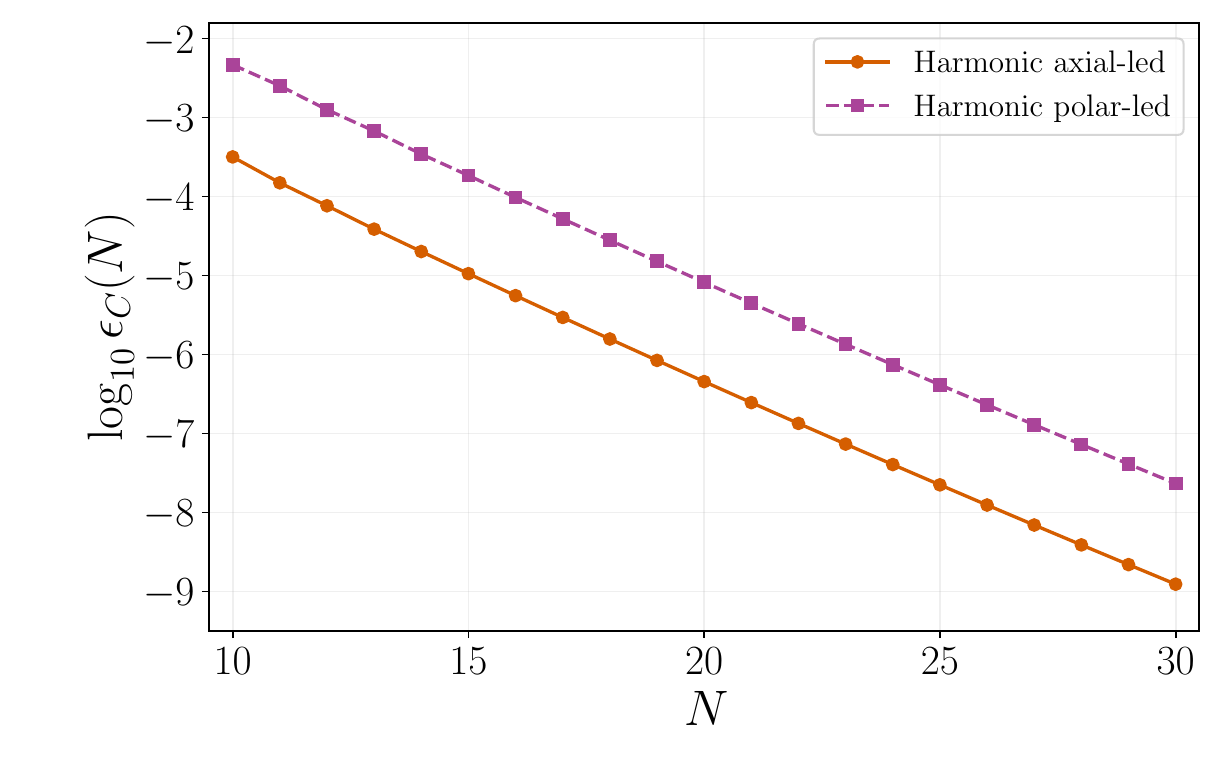}
    \caption{The base-10 logarithm of the relative harmonic-gauge constraint violation $\epsilon_C$, defined in Eq.~\eqref{eq:metrics_diagnostic_norms}, as a function of the spectral order $N=N_y=N_\chi$ for the axial-led and polar-led 022 modes of a Kerr black hole with $a=0.95$.
    The constraint violations are evaluated independently of the reduced tensor wave equations.
    Both sectors exhibit approximately exponential convergence with increasing spectral order, despite the harmonic gauge conditions not being explicitly enforced in the eigenvalue problem.}
    \label{fig:harmonic_constraint}
\end{figure}

We also investigate whether the harmonic gauge conditions are satisfied by the metric perturbations obtained from the reduced tensor wave equations.
Figure~\ref{fig:harmonic_constraint} shows the relative harmonic-gauge constraint violation $\epsilon_C$ [defined by Eq.~\eqref{eq:metrics_diagnostic_norms}] for the axial-led and polar-led 022 modes of a Kerr black hole with $a=0.95$, as a function of the spectral order $N=N_y=N_\chi$.
For both reflection sectors, $\log_{10}\epsilon_C$ decreases approximately linearly with $N$, consistent with exponential spectral convergence.
At $N=30$, the constraint violations reach $1.24\times10^{-9}$ and $2.32\times10^{-8}$ for the axial-led and polar-led sectors, respectively.
These results support the convergence of the computed metric perturbations toward solutions satisfying the harmonic gauge conditions, even though these conditions are not explicitly imposed in the eigenvalue problem.

\subsection{Quasinormal-mode frequencies}

\begin{figure*}[htp!]
\centering  
\includegraphics[width=0.47\linewidth]{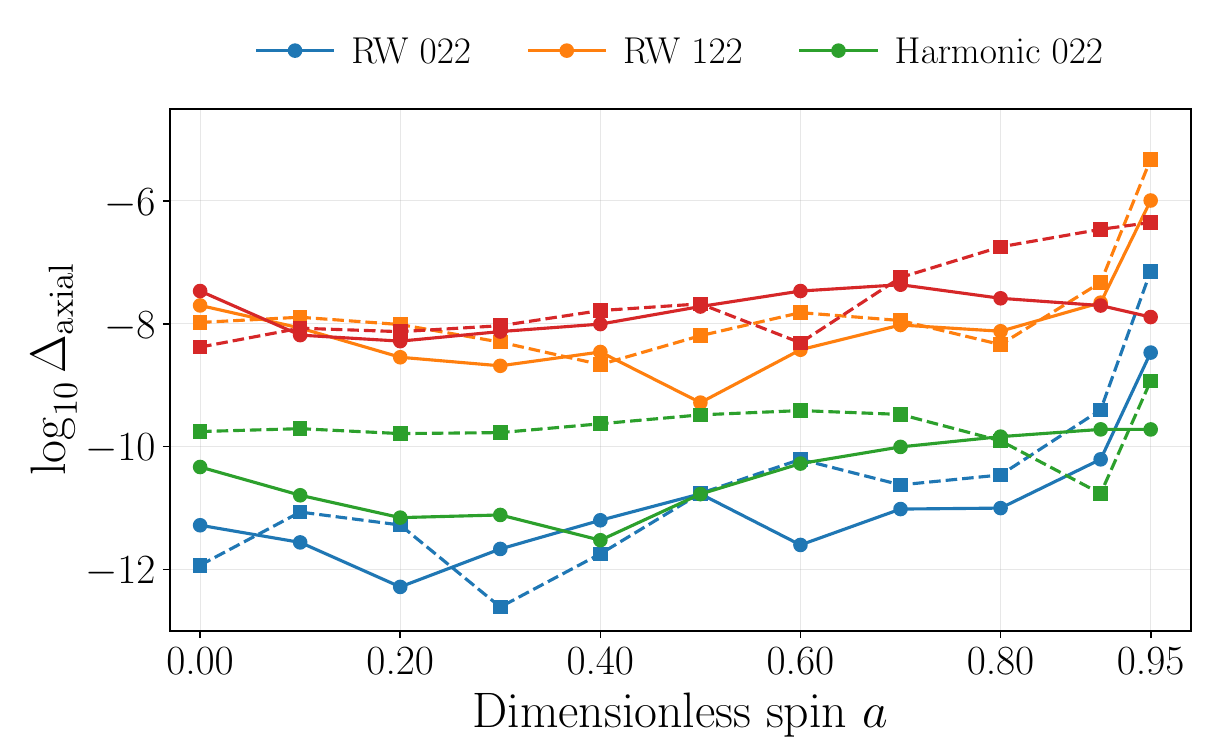}
\includegraphics[width=0.47\linewidth]{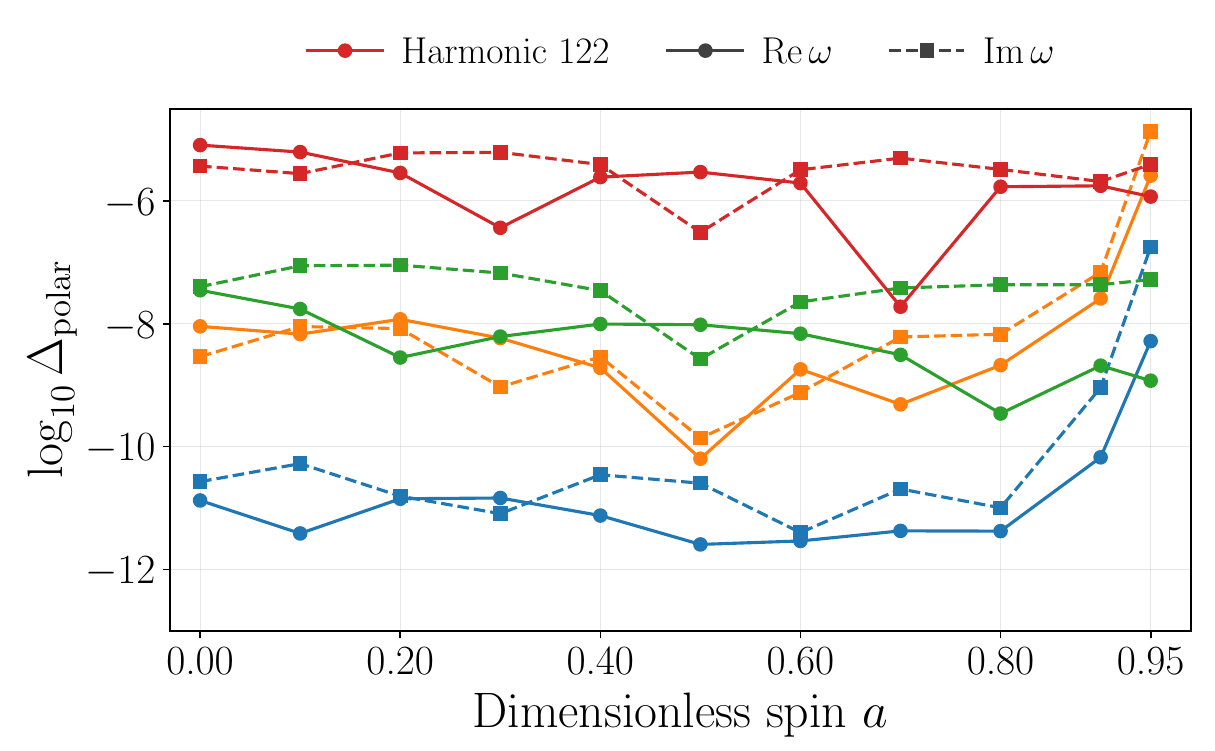}
\caption{Relative fractional errors in the real and imaginary parts of the gravitational quasinormal-mode frequencies computed with METRICS in the Regge-Wheeler (RW) and harmonic gauges, relative to the frequency obtained by solving the Teukolsky equation using the continued-fraction method, as functions of the dimensionless spin $a$.
The left and right panels show the axial-led and polar-led sectors, respectively, for the $(n,\ell,m)=(0,2,2)$ and $(1,2,2)$ modes.
Solid lines with circles and dashed lines with squares represent the errors in the real and imaginary parts of the frequencies, respectively.
Both panels have the same vertical scale.
All METRICS calculations use $(N_y,N_\chi)=(32,15)$ and angular quadrature order of 26.
The Regge-Wheeler calculations use double precision and the harmonic calculations use mixed precision. 
Lines connect the eleven sampled spins.
}
\label{fig:relative_err}
\end{figure*}

To further investigate the accuracy of METRICS, we now compare the quasinormal-mode frequencies of different dimensionless spins obtained by METRICS ($\omega_{\rm METRICS}$) in the Regge-Wheeler and harmonic gauges with those computed by solving the Teukolsky equation ($\omega_{\rm CF}$). 
The relative fractional errors in the real and imaginary parts of the frequencies are defined by
\begin{equation}
 \Delta_{\rm Re/Im}=\left|\frac{\omega^{\rm Re/Im}_{\rm METRICS}-\omega^{\rm Re/Im}_{\rm CF}}
 {\omega^{\rm Re/Im}_{\rm CF}}\right|, 
\end{equation}
where the subscripts and superscripts Re and Im stand for the real and imaginary parts of the frequencies respectively. 
Figure~\ref{fig:relative_err} shows these errors for the 022 and 122 modes over $0\leq a \leq0.95$ at eleven sampled spins. 
All metric solutions use $(N_y,N_\chi)=(32,15)$ and fix the angular quadrature order at 26. 
As mentioned, frequencies in the Regge-Wheeler gauge are solved using double precision, whereas frequencies in the harmonic gauge are evaluated using the spectral operator and residuals in extended precision and the Newton-Raphson algorithms using double-precision LU factorization. 
All solutions satisfy the numerical termination criteria. 
Observe that the fractional errors in both frequency components are below $1.8\times10^{-7}$ for the 022 mode and $1.4\times10^{-5}$ for the 122 mode at the sampled spins. 
These results demonstrate the accuracy of both implementations at the adopted spectral truncation.
Differences in numerical accuracy cannot be attributed to the gauge choice alone, as the two implementations also differ in their spectral representations and arithmetic precision.

\subsection{Curvature reconstruction}

\begin{figure*}
    \centering
    \includegraphics[width=\textwidth]{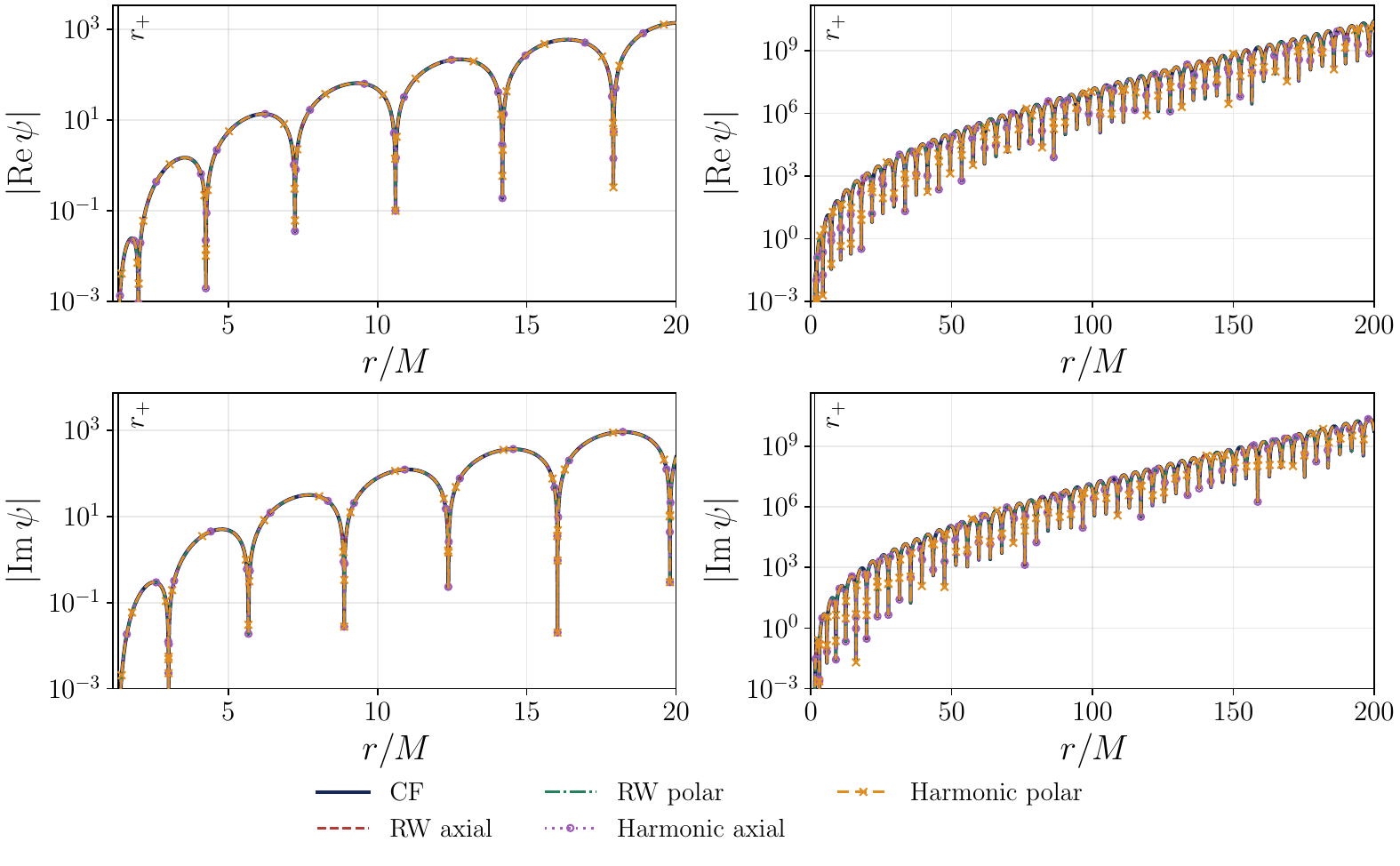}
    \caption{Absolute values of the real (top) and imaginary (bottom) parts of the Teukolsky perturbation function $\psi=(r-iMa\cos\theta)^4 \psi_4$ for the $(n,\ell,m)=(0,2,2)$ gravitational QNM of a Kerr black hole with $a=0.95$.
    The left and right panels show the radial profiles up to $20M$ and $200M$, respectively.
    The solid curve is the continued-fraction (CF) solution, while the other curves are reconstructed from the axial-led and polar-led metric perturbations in the Regge-Wheeler and harmonic gauges.
    All four METRICS calculations use $(N_y,N_\chi)=(40,19)$ and $Q=30$.
    The Regge-Wheeler and harmonic calculations use double and mixed precision, respectively.
    The vertical lines denote the event horizon.}
    \label{fig:psi4_comparison}
\end{figure*}

\begin{figure}
    \centering
    \includegraphics[width=\columnwidth]{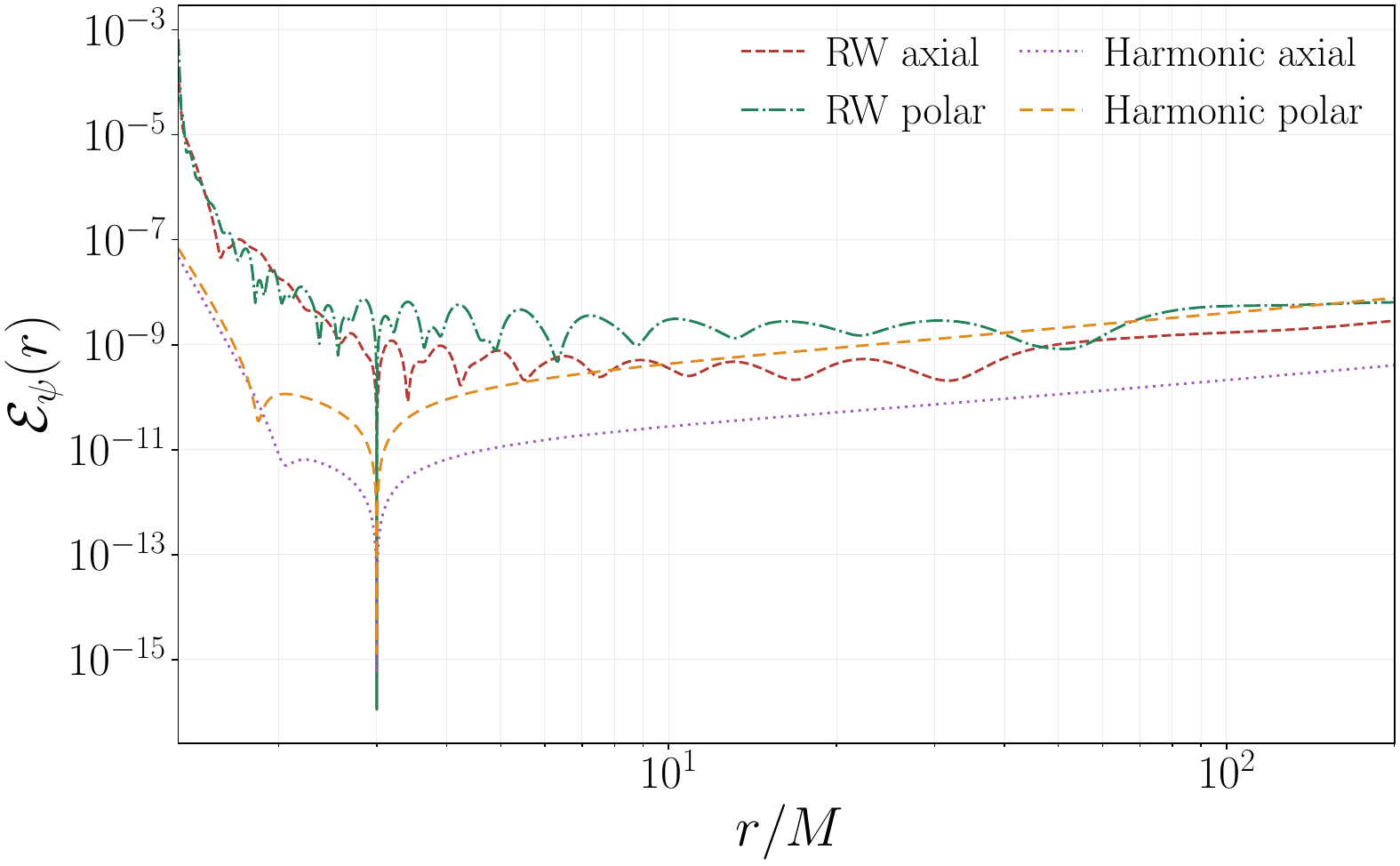}
    \caption{Pointwise relative errors in the Teukolsky perturbation function reconstructed from the metric perturbations in Fig.~\ref{fig:psi4_comparison}, relative to the continued-fraction solution.
    The sharp decrease in the errors at $r=3M$ results from the normalization condition $\psi(3M)=1$.
    A lower bound of $10^{-16}$ is imposed for visualization purposes.}
    \label{fig:psi4_error}
\end{figure}

To assess the accuracy of the metric perturbations computed using METRICS, we reconstruct the perturbation to the fourth Weyl scalar, $\psi_4$, and compare the Teukolsky perturbation function
\begin{equation}
\psi=(r-iMa\cos\theta)^4 \psi_4
\end{equation}
with the corresponding continued-fraction solution.
All solutions are expressed in Boyer-Lindquist coordinates using the Kinnersley tetrad and evaluated
at $t=\phi=0$ and $\theta=\pi/2$.
Each reconstruction uses its independently computed quasinormal-mode frequency and is normalized such that
$\psi(3M)=1$.
As shown in Fig.~\ref{fig:psi4_comparison}, the radial profiles obtained from both gauge formulations agree
with those of the continued-fraction solution.

We quantify this agreement by the pointwise relative error
\begin{equation}
    \mathcal{E}_\psi(r)=
    \frac{|\psi_{\rm metric}(r)-\psi_{\rm CF}(r)|}
         {|\psi_{\rm CF}(r)|}.
    \label{eq:psi4_relative_error}
\end{equation}
Figure~\ref{fig:psi4_error} shows the relative errors over 11,001 sampled radii in the interval $r_++0.01M\leq r\leq200M$.
The maximum errors are $1.74\times10^{-4}$ and $6.67\times10^{-4}$ for the axial-led and polar-led Regge-Wheeler solutions, respectively, and $4.62\times10^{-8}$ and $6.85\times10^{-8}$ for the corresponding harmonic-gauge solutions.
In all four cases, the maximum error occurs at the innermost sampled radius.
When restricting the comparison to $2M\leq r\leq200M$, the maximum errors of all four solutions are below $1.9\times10^{-8}$.

The differences between the two formulations are most pronounced near the event horizon. 
One possible explanation is that the coordinate-transformed Regge-Wheeler ansatz contains explicit horizon poles, whose cancellation in the curvature reconstruction may amplify discretization and arithmetic errors.
However, differences in the spectral representations and arithmetic precision prevent us from attributing the observed differences to the gauge choice alone.
The agreement with the continued-fraction solution provides an independent validation of the metric eigenfunctions computed using METRICS.

\section{Concluding remarks}

In this paper, we present an extended version of METRICS that implements both the Regge-Wheeler and harmonic gauges in hyperboloidal coordinates. 
Through a series of numerical tests, we demonstrate that the quasinormal-mode frequencies and the Weyl scalar $\psi_4$ reconstructed from the metric perturbations computed in both gauges are consistent with those obtained by solving the Teukolsky equation.
These comparisons validate the implementation and establish METRICS as a reliable numerical code base that researchers can adapt for other applications.

The extended METRICS offers several improvements over its original implementation.
First, hyperboloidal slicing incorporates the asymptotic phases of the perturbations into the coordinate system, reducing the need to explicitly handle divergent asymptotic factors.
Second, the perturbation operators are assembled numerically at the collocation and quadrature points, eliminating the need for an explicit symbolic construction of the linearized field equations.
The implementation in \texttt{Python} further removes the dependence on proprietary symbolic computation software, improving the accessibility and extensibility of the code.
Third, the inclusion of the harmonic gauge provides an alternative formulation based on coupled tensor wave equations.
In particular, our numerical results demonstrate that this formulation can improve the accuracy of curvature reconstruction near the event horizon.
Beyond the applications considered in this work, the extended METRICS provides a basis for investigating more general black-hole perturbation problems, including those involving additional fields and inhomogeneous source terms.

\section*{Acknowledgements} This work employs large language models (LLMs), specifically ChatGPT 6.3 Astra Max for coding, documentation, and ChatGPT 6.2 Sol High for manuscript structuring and drafting. 
The author maintained strict oversight over all LLM applications and rigorously reviewed all generated content. 
The author thanks Leif Lui for useful discussion. 
A.K.W.C. acknowledges full support from the Title-E Fellowship at St John's College, University of Cambridge.

\section*{Data Availability}The source code, documentation, and numerical examples of METRICS are publicly available at \url{https://github.com/akwchung2026/METRICS} under the BSD 3-Clause License.


\vspace{1cm}
\bibliographystyle{apsrev4-1}
\bibliography{references}

\end{document}